\documentclass[11pt,a4paper]{article}
\usepackage[margin=1in]{geometry}
\usepackage[T1]{fontenc}
\usepackage[utf8]{inputenc}
\usepackage{lmodern}
\usepackage{textcomp}
\usepackage{amsmath,amssymb,bm}
\usepackage{graphicx}
\usepackage{xcolor}
\usepackage[labelfont=bf,labelsep=period]{caption}
\usepackage[colorlinks=true,linkcolor=blue,citecolor=blue,urlcolor=blue]{hyperref}
\usepackage{setspace}
\graphicspath{{figures/}}
\DeclareUnicodeCharacter{2086}{\textsubscript{6}}
\DeclareUnicodeCharacter{2020}{\textdagger}
\DeclareUnicodeCharacter{0130}{\.{I}}

\hypersetup{pdftitle={Benchmarking DT-ARPES: A Data Analysis Tool for Time- and Angle-Resolved Photoemission Spectroscopy}}
\begin{document}
\begin{center}
{\Large\bfseries Benchmarking DT-ARPES: A Data Analysis Tool for Time- and Angle-Resolved Photoemission Spectroscopy\par}
\vspace{1em}
Iftakhar Bin Elius\textsuperscript{1,*}, Nathan Valadez\textsuperscript{1}, Abul K. Azad\textsuperscript{1}, Henry Kapteyn\textsuperscript{2}, Madhab Neupane\textsuperscript{3}, Filip Ronning\textsuperscript{4}, Antoinette J Taylor\textsuperscript{1}, Margaret Murnane\textsuperscript{2} and Tika R. Kafle\textsuperscript{1,†}\par
\vspace{0.6em}
{\small
\textsuperscript{1}Center for Integrated Nanotechnologies, Los Alamos National Laboratory, Los Alamos, NM 87545, USA\par
\textsuperscript{2}JILA, University of Colorado Boulder, 440 UCB, Boulder, Colorado 80309, USA\par
\textsuperscript{3}Department of Physics, University of Central Florida, Orlando, FL 32816, USA\par
\textsuperscript{4}Los Alamos National Laboratory, Los Alamos, NM 87545, USA\par
\vspace{0.4em}
\textsuperscript{*} ibe@lanl.gov\quad \textsuperscript{†} tika.kafle@lanl.gov\par
}
\end{center}
\begin{abstract}
Time- and angle-resolved photoemission spectroscopy (tr-ARPES) is a pump-probe spectroscopy technique for investigating the evolution of electronic states and quasiparticle interactions after a material is excited. Data analysis of tr-ARPES is challenging due to its multidimensional nature and the interplay of multiple coupled physical processes, where extracting reliable physical quantities requires separating population dynamics and spectral changes from overlapping instrumental effects. Here we present DT-ARPES, a Data Analysis Software Toolkit for tr-ARPES, that combines data processing, visualization, physical modeling, and uncertainty analysis within a reproducible workflow. It includes experimental and synthetic datasets to test each capability. The capabilities include population kinetics, Fermi-edge detection, electronic thermometry, electronic band features and gap tracking, coherent-mode analysis, self-energy extraction to decouple quasiparticle interactions, and dynamical features extraction using singular value decomposition of the data matrix. We demonstrate its application to two experimental and one synthetic dataset to validate the accuracy of these methods. The benchmarks show accurate recovery of shared relaxation times and coherent-mode frequencies, while revealing biases introduced by spectral-window selection, gap-fitting models, and reference-band assumptions. Analyses of transient superconducting and charge-density-wave gaps and dispersion kinks further demonstrate the toolkit's scope. By combining complementary methods, statistical diagnostics, and replayable analysis recipes, DT-ARPES helps distinguish reliable physical results from model-dependent estimates and provides a benchmark for developing future trARPES analysis methods.
\end{abstract}
\section{INTRODUCTION:}\label{introduction}

An ultrafast optical pump pulse can drive a material out of equilibrium faster than the lattice can respond, suppressing an ordered state and sometimes creating a metastable state unavailable at equilibrium~~\cite{DeLaTorre2021,Basov2017,Giannetti2016}. Angle-resolved photoemission spectroscopy (ARPES) maps the spectral function, \(A\left( \mathbf{k},\omega \right)\), in energy and momentum space~~\cite{Damascelli2003,Sobota2021}. Its pump-probe extension, time-resolved ARPES (tr-ARPES), adds the time delay between the pump and probe pulses as a third axis \cite{Boschini2024,Smallwood2016,Bovensiepen2012}, with each snapshot capturing the electronic response averaged over the probe-pulse duration \cite{Freericks2009}. Advances in ultrashort extreme-ultraviolet sources \cite{Rohde2016}, high-repetition-rate drivers \cite{Puppin2019}, and improved detection systems \cite{Maklar2020} have expanded these capabilities \cite{Boschini2024}. However, data processing that involves calibration, spectral decomposition, fitting, and uncertainty assessment in a reproducible workflow remains challenging. In semimetals and semiconductors, trARPES reveals the stepwise relaxation and cooling of Dirac carriers \cite{Gierz2013,Johannsen2013}, band-structure changes \cite{Cabo2015,Ulstrup2016}, intervalley scattering \cite{Bertoni2016}, and dark excitons \cite{Madeo2020}. In ordered phases, it tracks band oscillations driven by coherent lattice motion \cite{Sobota2014,Papalazarou2012,Gerber2017,Hein2020} and the suppression and recovery of electronic gaps \cite{inverted_CDW_kafle_2022}. In superconductors, trARPES measurements track the pairing gap together with the excited carriers \cite{Smallwood2012,Perfetti2007}, and reveal whether the gap closes or fills \cite{Parham2017}, and if its loss reflects the pairing amplitude or the phase coherence \cite{Boschini2018}. In charge-density-wave (CDW) \cite{Regmi2023GdTe3,Elius2026EuTe4}, the signatures include gap melting with amplitude-mode softening \cite{Schmitt2008}, collapse of charge order \cite{Rohwer2011,Petersen2011}, time-domain classification of CDW insulators~~\cite{Hellmann2012}, and recovery influenced by topological defects \cite{Zong2019}. Further, the extracted band-dispersion kink and self-energies provide signatures of electron-boson interactions\cite{Zhang2014,Rameau2014,Rameau2016,Na2019}.\\
Available open-source packages, including PyARPES \cite{Stansbury2020}, ARpest~~\cite{ARpest2026}, xARPES~~\cite{Xarpes2026}, and ERLabPy~~\cite{Erlabpy}, offer complementary photoemission analysis tools. Here we focus on linking time-dependent measurements with a common data structure while preserving the connection between processing choices, extracted parameters, and uncertainties.\\
We introduce DT-ARPES as a platform for evaluating and reproducing the tr-ARPES data-analysis workflow. Figure~1 gives an overview: measured and synthetic delay series are loaded into one data object, undergo correction and reduction, and pass to analysis modules with common statistical tools, which return dynamical parameters with their uncertainties. Each registered operation is recorded for replay, while known synthetic inputs provide benchmarks for parameter recovery. Section~II describes the data model, architecture, and analysis assumptions. Subsequent sections test recovery against synthetic inputs (supplementary table~T1), while experimental data sets, series~A and~B, on two different transition metal dichalcogenides illustrate their application to the measured spectra. The benchmarks include photoexcited electron-boson responses motivated by prior theoretical work \cite{Sentef2013,Kemper2014}, and assess numerical accuracy, how well parameters are constrained, and sensitivity to model choice.

\section{METHODS:}\label{methods}

\subsection{The DT-ARPES Platform}\label{the-dt-arpes-platform}

The analysis workflows reported here use DT-ARPES version 2.2.3, coded mostly in Python. For data handling and scientific calculations libraries like Pandas, NumPy and SciPy were used \cite{Harris2020,Virtanen2020}, with a graphical interface built with PyQt and PyQtGraph. Figure~1 shows the platform and data flow. The central data object, the time- and angle-resolved photoemission intensity \(I(E,k,t)\), where \(E\) is the electron energy, \(k\) is the momentum coordinate along the measured cut, and \(t\) is the pump-probe delay, is stored as a three-dimensional array with calibrated axes and experimental metadata. The in-plane momentum is specified by \(\mathbf{k}_{\parallel} = \left( k_{x},k_{y} \right)\), whereas the out-of-plane component \(k_{\bot} = k_{z}\) can be investigated through measurements at different photon energies \(h\nu\). Static spectra are treated as individual frames of a delay series, so the spectral analyses also apply to equilibrium data.

Measured and synthetic datasets use the same import tools (Fig.~1, left), supporting HDF5, NeXus, Igor Pro waves, SPECS and Scienta SES exports, NetCDF files, NumPy arrays, text files, and folders that contain one detector image per time delay. A folder-monitoring mode adds frames during acquisition, making processed spectra and fits available as a scan progresses. Processed datasets are written in HDF5, with export to the NeXus NXmpes \cite{FAIRmat} and xarray conversion for exchange with other packages \cite{Stansbury2020,Erlabpy}.

The platform separates the numerical analysis core, an operation registry, and linked graphical views. The numerical core (Fig.~1, center) provides data corrections and reductions (Sec.~II B) and the analysis modules (Secs.~II C--II G). All modules share statistical tools for model comparison and uncertainty estimation (Sec.~II H). Users select regions of interest, integration windows for energy and momentum distribution curves, and delay frames in a central image view. Changing these selections updates the corresponding curves and fits. The graphical interface and scripts (Fig.~1, top) invoke the same routines, ensuring consistent results.

Processing operations that transform the data object, such as cropping, binning, normalization, axis calibration, and Fermi-level referencing, are registered with their parameters, and plugins can add further operations. An analysis journal records each applied step with its parameters and the versions of the toolkit and of its numerical libraries. It supports export as a JSON recipe (green path in Fig.~1) that can be replayed on the same or another dataset independently of the interface. Batch processing applies recipes and fitting settings across a series of files, returning parameter tables with uncertainties.

Synthetic data generators store the injected parameters in the metadata of the data object. These stored values bypass the analysis and are compared with extracted results at the benchmarking stage (orange path in Fig.~1). Automated test suites repeat this comparison as regression checks after software changes. Separating data storage, analysis, and processing history enables controlled comparisons between estimators, including the transient-coupling benchmark in Sec.~III H.

\subsection{Observable, Corrections, and Datasets}\label{observable-corrections-and-datasets}

The measured intensity provides a starting point for analysis. In equilibrium and within the sudden approximation, the ARPES intensity is

\begin{equation}\label{eq:1}
I\left( \mathbf{k},\omega \right)\mspace{6mu} \propto \mspace{6mu}\left| M\left( \mathbf{k},\omega \right) \right|^{2}\, f(\omega,T)\, A\left( \mathbf{k},\omega \right)\mspace{6mu} \otimes \mspace{6mu} R_{E,k},
\end{equation}

where \(M\) is the photoemission matrix element, \(f\) is the Fermi-Dirac distribution, \(A\) is the spectral function, and \(R_{E,k}\) describes the energy and momentum resolution \cite{Damascelli2003,Sobota2021}. Following excitation, the occupation may be nonthermal, and changes in the electronic and bosonic populations can modify the spectral function through self-energy. The finite probe duration also introduces temporal averaging, making Eq.~(1) an approximate description of each time-delay frame \cite{Freericks2009}. Consequently, electron--boson signatures can change even at constant coupling \cite{Sentef2013}. Three data representations are used throughout this work (Fig.~1): energy distribution curves (EDCs), \(I(E)\), for Fermi-edge and gap analysis; momentum distribution curves (MDCs), \(I(k)\), for self-energy extraction and band-position tracking; and traces integrated over an energy--momentum region of interest (ROI), \(I(t)\), for population kinetics. Their representation depends on the selected spectral window and the model assumptions.

Instrumental effects are addressed by the corrections listed in Fig.~1. The pump--probe cross-correlation is approximated by a Gaussian instrument response function (IRF) of width \(\sigma_{IRF}\), convolved with kinetic models to fit the measured data directly. The width is estimated from a hot-electron rise and is reported together with the selected model and fitting window (Sec.~II H). Fermi-edge curvature, space charge, and surface photovoltage can distort the energy axis \cite{Hellmann2009,Oloff2016}. Photoinduced shifts are assessed using a deep reference region assumed to remain unchanged by excitation, and the reference-derived rigid shift \(\Delta E(t)\) is corrected before EDC analysis. This correction removes the displacement common to the whole spectrum; the feature-specific shifts that remain are analyzed with the peak-tracking tools of Sec.~II C, with implications for gap estimation discussed in Sec.~III G. Repeated scans are aligned in \(t_{0}\), \(E_{F}\), and \(k\) before averaging to reduce drift-induced broadening. Photon-transfer calibration of detector gain and read noise \cite{Janesick2007} provides per-pixel variance estimates that include counting and detector contributions. These estimates supply the weights used in fitting and in the uncertainty analysis of Sec.~II H.

Two complementary classes of datasets are used. Experimental data series~A and~B demonstrate application of the workflow on measured spectra, while synthetic datasets provide benchmarks against known inputs. These include hot-electron cooling, band oscillations, a Fermi-level (\(E_{F}\)) shift, superconducting and CDW gap dynamics with an amplitude mode, coherent phonons with two excitation mechanisms, a transiently quenched Einstein-mode kink, and intervalley transfer. The analysis routines receive only the simulated spectra; extracted parameters are then compared with the stored inputs. Tests using different models, including thermometry with a dispersing band and phenomenological CDW gap fitting, assess model sensitivity. The measured series retain the additional calibration steps required to determine \(E_{F}\) and convert emission angle to momentum.

\subsection{Population Kinetics and Peak Tracking}\label{population-kinetics-and-peak-tracking}

The population-analysis module integrates intensity over a selected energy--momentum ROI to obtain a delay-dependent spectral-weight trace. Carrier relaxation can involve stepwise transitions through coupled states \cite{Gierz2013,Johannsen2013,Bostwick2007} and transfer between valleys \cite{Cabo2015,Bertoni2016}, while restricted scattering phase space near \(E_{F}\) can lengthen quasiparticle lifetimes \cite{Bauer2015}. The trace is fitted with a kinetic model to extract effective relaxation parameters for the selected window. The baseline model combines exponentials with onset \(t_{0}\), convolved with the Gaussian IRF,

\begin{equation}\label{eq:2}
F(t) = \sum_{i}^{}\frac{A_{i}}{2}\,\exp\left( \frac{\sigma^{2}}{2\tau_{i}^{2}} - \frac{t - t_{0}}{\tau_{i}} \right)erfc\left( \frac{\sigma}{\sqrt{2}\,\tau_{i}} - \frac{t - t_{0}}{\sqrt{2}\,\sigma} \right),
\end{equation}

where \(\sigma = \sigma_{IRF}\). The scaled complementary error function, \(erfcx\), ensures numerical stability when \(\tau_{i} \ll \sigma\). Joint fitting of \(\sigma\), \(t_{0}\), and \(\tau_{i}\)~~\cite{Marquardt1963} accounts for their correlations. Uncertainty in independently fixed parameters is considered when interpreting the fitted intervals. Model-selection criteria determine the number of components (Sec.~II H). The extracted time constants describe relaxation times of the selected window, and their assignment to microscopic processes requires additional evidence, including energy and momentum dependence.

Global analysis fits shared lifetimes across spectral regions while allowing their amplitudes to vary, producing decay-associated spectra (DAS) \cite{vanStokkum2004,Slavov2015}. Variable projection separates the linear amplitudes from the nonlinear optimization \cite{Golub1973}. Opposite-sign DAS amplitudes on two pockets indicate opposing intensity changes consistent with intervalley transfer \cite{Bertoni2016}. A regularized lifetime-density map \(a(\tau)\) provides a complementary description on a logarithmic lifetime grid \cite{LawsonHanson1974,Hansen1992}, helping identify time scales for discrete kinetic models (Sec.~III D).

ROI traces primarily reflect occupation dynamics when changes in spectral position, width, and matrix elements are small within the integration window. Energy shifts and transient broadening can also move intensity across ROI boundaries \cite{Rameau2014,Hellmann2009,Oloff2016,Ulstrup2015}. To distinguish these contributions, each frame's EDC is fitted with resolution-convolved peak profiles and a smooth background. Peak positions and widths are tracked with resampling-based uncertainties that account for correlations between components \cite{Efron1993}. The common shift is compared with the independently fitted \(E_{F}(t)\) (Sec.~II D), while width changes are reported as linewidth dynamics. Fitted components are assigned to individual bands on the basis of independent spectral information, such as the measured dispersion.

\subsection{Electronic and Lattice Thermometry}\label{electronic-and-lattice-thermometry}

Immediately after excitation, carriers may have a nonthermal distribution. Carrier-carrier scattering can establish an approximately thermal distribution within a few tens to hundreds of femtoseconds~~\cite{Rethfeld2002,Fann1992}, allowing a single electronic temperature to describe the occupation near \(E_{F}\)~~\cite{Perfetti2007,Lisowski2004}. We extract \(T_{e}(t)\) by fitting momentum-integrated EDCs near \(E_{F}\) with a Fermi--Dirac distribution multiplied by a slowly varying density of states and convolved with a Gaussian resolution function. The calibrated resolution width \(\sigma_{res}\) is held fixed, while the edge position varies. The same fit is applied to determine the apparent Fermi-edge shift, \(\mu(t) = E_{F}(t) - E_{F}( - \infty)\), which also represents the chemical-potential shift once extrinsic shifts are corrected (Sec.~II B).

Temperature is best constrained when the thermal broadening exceeds the instrumental resolution, \(k_{B}T \gtrsim \sigma_{res}\), and when the fitting window is wide compared with the thermal energy, reducing correlation between \(T_{e}\) and \(E_{F}\). Profile-likelihood intervals quantify how well each parameter is identified in a given frame. Unmodeled band features can absorb thermal broadening, so the density-of-states model must represent the selected window. Comparing different windows tests this model's sensitivity. Cooling is analyzed using the two-temperature model \cite{Anisimov1974}. The fitted energy-transfer parameter \(g\) is related to \(\lambda\langle\Omega^{2}\rangle\) through Allen's relation \cite{Allen1987} within the assumptions of that model-energy transfer to a single thermal phonon bath. Mode-selective energy transfer requires an extended description \cite{Na2019,Waldecker2016}. Lattice thermometry based on Debye--Waller suppression of a reference feature \cite{Waldecker2016,Peng1996,Warren1969} is also implemented as an additional constraint on energy transfer. Here, it is checked only for internal consistency, since the synthetic datasets specify the electronic temperature.

\subsection{Model-Free Decomposition and Coherent Modes}\label{model-free-decomposition-and-coherent-modes}

Singular-value decomposition (SVD) separates dominant spectral and temporal patterns as an exploratory reduction, without assuming a particular kinetic model or lineshape. After subtraction of the mean pre-pump image, the difference dataset \(\Delta I(E,k,t)\) is decomposed into spectral patterns \(u_{i}(E,k)\) and temporal amplitudes \(v_{i}(t)\), ordered by their contribution to the variance. The retained rank is selected using an optimal hard-threshold rule developed for additive white noise~~\cite{Gavish2014}. The rule is most reliable when the noise is close to white. For heteroscedastic or correlated noise, the singular-value spectrum is inspected together with the threshold. Momentum-integrated profiles classify components as occupation-like (single-signed) or lineshape-like (derivative-shaped). Because integration can obscure distinctions between band motion and edge shifts, these labels are interpreted alongside the full spectral patterns and temporal amplitudes. SVD supports denoising and guides subsequent physical modeling.

In photoemission, a pump pulse shorter than a phonon period can launch coherent lattice motion, producing oscillations in the electronic structure \cite{Sobota2014,Papalazarou2012,Gerber2017,Hein2020,Perfetti2006}. Idealized displacive excitation of coherent phonons (DECP) and impulsive stimulated Raman scattering (ISRS) produce cosine-like (\(\varphi \approx 0\)) and sine-like (\(\varphi \approx - \pi/2\)) responses, respectively \cite{Zeiger1992,Merlin1997}. Phase assignments also depend on the time-zero convention, excitation response, and measured observable. For post-pump delays, peak positions or ROI traces are fitted with damped cosines and an incoherent background \(B(t)\), convolved with the IRF,

\begin{equation}\label{eq:3}
\Delta I(t) = \sum_{j}^{}A_{j}\, e^{- t/\tau_{d,j}}\cos\left( 2\pi f_{j}t + \varphi_{j} \right)*IRF(t) + B(t),
\end{equation}

with the number of modes compared using the information criteria (Sec.~II H). Fourier spectra identify candidate frequencies, but short records, background subtraction, and relaxation can introduce misleading peaks. The permutation test (Sec.~II H) and comparisons across separate delay windows assess their robustness before fitting. Matrix-pencil estimation \cite{Hua1990} provides complementary damped-mode estimates, and Lomb-Scargle periodograms~~\cite{Scargle1982} accommodate uneven sampling. Pixel-by-pixel lock-in demodulation at a validated frequency yields amplitude and phase maps, commonly termed frequency-domain ARPES. Small rigid band shifts produce opposite phases on the two band flanks, whereas uniform intensity changes can produce a nearly uniform phase~~\cite{Gerber2017,DeGiovannini2020}. Nonstationary responses, including CDW amplitude modes with time-dependent frequencies, are examined using short-time Fourier and wavelet spectrograms with ridge extraction \cite{Torrence1998,Hase2003}. A linear fit to the ridge summarizes the frequency drift over the analyzed interval.

\subsection{Gap Extraction}\label{gap-extraction}

Leading-edge shifts, symmetrized EDCs, tomographic densities of states \cite{Reber2012}, and Dynes lineshapes~~\cite{Dynes1978} measure the spectral gap differently and can produce substantially different estimates \cite{Hashimoto2014} in superconducting, semiconducting or Mott insulators \cite{Boschini2024,Boschini2018,Regmi2022Nb3I8,Regmi2023Nb3Br8}. DT-ARPES compares methods frame by frame. The primary estimator uses the symmetrized EDC, \(I_{s}(\omega) = I(\omega) + I( - \omega)\), which removes the Fermi-Dirac occupation factor without deconvolution when the spectrum is approximately particle-hole symmetric about a correctly referenced Fermi crossing. The symmetrized spectrum is fitted using the phenomenological self-energy \cite{Norman1998}

\begin{equation}\label{eq:4}
\Sigma(\omega) = - i\Gamma_{1} + \frac{\Delta^{2}}{\omega + i\Gamma_{0}}
\end{equation}

Here \(\Delta\) is the gap scale, \(\Gamma_{1}\) is a single-particle broadening, and \(\Gamma_{0}\) describes broadening associated with a finite pair lifetime. Their joint evolution distinguishes gap suppression from spectral filling within the adopted lineshape. The analysis relies on the accurate energy referencing described in Sec.~II B, approximate particle--hole symmetry, and an occupation for which symmetrization is appropriate. These conditions are assessed from the data and the energy referencing, independently of fit convergence. The fitted linewidths include instrumental broadening and are reported as effective widths. The model, Eq.~(4), is also applied phenomenologically to CDW spectra \cite{Schmitt2008,Rohwer2011,Petersen2011,Hellmann2012,Zong2019}, with its accuracy near maximal melting tested in Sec.~III G.

For gaps away from a Fermi crossing, including semiconductor gaps and separations between split bands, a second estimator tracks the facing band edges or peak centers. Available definitions include a half-maximum crossing, steepest-slope positions, or single-peak fits. Because these definitions give different absolute separations, their changes relative to the pre-pump mean are compared. A common rigid shift cancels in \(E_{high} - E_{low}\), but broadening, resolution, and overlapping features can move the apparent edges. The delay-dependent separation is therefore interpreted together with the positions and widths obtained from peak tracking.

\subsection{Self-Energy Extraction}\label{self-energy-extraction}

When the self-energy depends weakly on momentum (\(k\)), and the bare dispersion \(\varepsilon_{b}(k)\) is locally linear, each MDC at fixed \(\omega\) can be fitted with a Lorentzian. Its peak position \(k_{m}\) and half-width \(\Delta k\) give \cite{Valla1999,VallaSci1999,Kordyuk2005}

\begin{equation}\label{eq:5}
Re\,\Sigma(\omega) = \omega - \varepsilon_{b}\left( k_{m}(\omega) \right),\quad\quad Im\,\Sigma(\omega) = v_{b}\,\Delta k(\omega).
\end{equation}

Here \(v_{b}\) is the magnitude of the bare-band slope, and \(Im\,\Sigma\) is the nonnegative linewidth magnitude, i.e., the magnitude of the imaginary part of the retarded self-energy. Coupling to a boson of energy \(\Omega_{0}\) can produce a peak in \(Re\,\Sigma\) near \(- \Omega_{0}\) and a corresponding dispersion kink \cite{Bostwick2007,Lanzara2001}. The associated low-energy renormalization is characterized by

\begin{equation}\label{eq:6}
\lambda = - \left. \ \frac{\partial Re\,\Sigma(\omega)}{\partial\omega} \right|_{\omega \rightarrow 0^{-}}
\end{equation}

Equation~(5) takes the bare dispersion as an input. DT-ARPES combines three approaches: a reference band fitted away from the kink or obtained independently, a two-velocity kink estimate that works directly from the measured dispersion, and a Kramers--Kronig consistency check between \(Re\,\Sigma\) and \(Im\,\Sigma\)~~\cite{Kordyuk2005,Hofmann2009}. The reference band is calibrated before \(t_{0}\) and held fixed across time delays. Every delay then shares one analysis baseline, and the transient is measured relative to the pre-pump band. The two-velocity method uses measured slopes on either side of the kink. It approaches Eq.~(6) when the high-energy window reaches the unrenormalized dispersion. In the Einstein-mode benchmark, the high-energy window remains within the renormalized part, which produces an equilibrium offset that the benchmark quantifies. Re-estimating both slopes at every delay also changes the effective reference, making a fixed reference preferable for transient comparisons. The measured \(\lambda(t)\) is an effective spectral quantity, since occupation and spectral-weight redistribution also contribute to the MDC-inferred renormalization \cite{Sentef2013,Kemper2014}.

\subsection{Statistical Validation}\label{statistical-validation}

All analysis modules share a statistical framework for model selection, uncertainty estimation, oscillation testing, and residual checks (Fig.~1). Candidate kinetic and oscillatory models are compared using information criteria, including the corrected Akaike information criterion (AICc) and the Bayesian information criterion (BIC) \cite{Akaike1974,Schwarz1978,Burnham2002}. These criteria compare support within the tested model set. Residual checks identify unexplained structure and correlations that can remain even when the fit has a high coefficient of determination \cite{Durbin1950,Wald1940}.

Optimizer covariance estimates rely on a local quadratic approximation to the objective function, which is accurate for well-constrained parameters away from their boundaries. Strongly correlated parameters, such as the IRF width and a short lifetime, or the fitted gap and its broadening parameters, require broader assessment. DT-ARPES therefore also uses residual-resampling bootstrap \cite{Efron1993}, profile likelihood \cite{Avni1976}, and ensemble Markov-chain Monte Carlo (MCMC)~~\cite{Goodman2010,ForemanMackey2013}, with convergence assessed using \(\widehat{R}\)~~\cite{Gelman1992}. Bootstrap measures variation across resampled residuals under the assumed noise model. Profile likelihood varies one parameter while refitting the others, whereas MCMC samples the posterior distribution defined by the likelihood and priors. Confidence intervals and posterior credible intervals retain their respective definitions. Agreement between them confirms the precision of a parameter within the adopted model, and accuracy is tested separately against known inputs, as in the gap benchmark of Sec.~III G.

Oscillatory candidates are tested using a permutation test that disrupts phase coherence while retaining the empirical distribution of the sampled values. This requires exchangeable noise, typically independent residuals with a common distribution after background subtraction. The examples use \(200\) permutations to estimate a \(99\%\) threshold for the tested statistic and frequency range. Peaks exceeding this threshold are treated as statistically supported under these assumptions. IRF calibration is assessed by varying the kinetic model and fitting window, and the recovered \(\sigma_{IRF}\) is reported with these choices and its uncertainty. A short lifetime is considered resolved only when the joint fit constrains it independently of the IRF width and onset; comparison with the delay sampling interval alone is insufficient.

\section{RESULTS AND DISCUSSION:}\label{results-and-discussion}

The following sections evaluate the analysis workflow using synthetic benchmarks and experimental spectra. Synthetic datasets test parameter recovery against known inputs, while experimental series demonstrate practical application. Following the modules in Fig.~1, each subsection describes the analysis purpose, processing steps carried out by the software, and then presents the corresponding results. The discussion emphasizes the quantities extracted, their sensitivity to model choice, and how well the parameters are constrained. Numerical values illustrate recovery accuracy or the conditions under which each method is reliable.

\subsection{Population Dynamics}\label{population-dynamics}

A direct trARPES observable is the transient redistribution of photoemission intensity: carriers appear above \(E_{F}\), occupied bands lose intensity, and both signals relax. Their rise and decay times provide an initial description of the response. This subsection evaluates their extraction and the selection of relaxation components supported by the data.

The workflow has four steps: selecting ROIs on a reference frame; subtracting the mean pre-pump image to form difference maps; integrating intensity within each ROI at every delay; and fitting the trace with the IRF-convolved kinetic model of Eq.~(2), with the onset, IRF width, and relaxation times optimized jointly. Models with different numbers of components are then ranked by the information criteria and residual checks (Sec.~II H). Selected region specific rise and decay pattern can be instrumental in harnessing the underlying physics from electronic bands of different origin in quantum materials like Dirac~~\cite{Regmi2023NdSbTe,Elius2025TbSbTe,Valadez2025DySbTe,Elius2025ErSbTe,Sakhya2024YbTi3Bi4,Sakhya2025LaTi3Bi4,Kafle_NaCd3As4_2025,kafle_Tb166_2026,kafle_luttinger_liquid_2026} and Weyl semimetals \cite{Hein2020,Yan2017TopologicalSemimetals}.

Figure~2 shows the workflow for series~A. ROI2 contains the occupied band near \(E_{F}\), and ROI1 samples the region above it {[}panel~(a){]}. The difference map and the energy--delay maps {[}panels~(b)--(d){]} show gain above \(E_{F}\) and loss in the band. Both traces rise over approximately 150--250~fs and relax within 500 to 600~fs {[}panel~(f){]}. Their opposing changes indicate spectral-weight redistribution across \(E_{F}\). The fit also reports how well each parameter is determined. Despite high fit quality, some fitted parameters remain poorly constrained. One fast component returns uncertainties exceeding the scan duration, while the fitted IRF widths fall below the delay sampling step. The software flags both as unresolved and highlights the need for an independent calibration or denser sampling. Parameter constraints and uncertainties are therefore reported alongside fit quality.

The synthetic benchmarks further demonstrate the importance of model selection. For the cooling dataset, whose generator contains three time constants, a single-exponential fit converges with a high coefficient of determination and returns one effective time constant in place of the three injected ones. The corrected Akaike criterion (AICc) favors two exponentials plus a constant, and the Durbin--Watson statistic confirms reduced residual autocorrelation. The selected model therefore reflects the information recoverable from the data rather than necessarily reproducing every injected component. For the intervalley benchmark, global fitting uses shared lifetimes across all pixels, with linear amplitudes eliminated by variable projection. It recovers both injected time constants (180 and 900~fs) to within 1~ps. The accompanying DAS have opposite-sign lobes on the two pockets, as expected for the injected redistribution process \cite{Bertoni2016}.

\subsection{Thermalization and the Transient Fermi Edge}\label{thermalization-and-the-transient-fermi-edge}

Once the carriers thermalize among themselves, the Fermi-edge width and position provide estimates of the electronic temperature and the apparent Fermi-level shift at each delay. These two quantities are the inputs to energy-transfer models, while the edge position also provides the reference for gap extraction (Sec.~III G). This subsection examines how reliably the frame-by-frame edge fit determines them.

For each frame, DT-ARPES fits the momentum-integrated EDC near \(E_{F}\) with a Fermi--Dirac function multiplied by a slowly varying density of states and convolved with the fixed Gaussian resolution, and stores the temperature, the edge position, and their uncertainties. The resulting \(T_{e}(t)\), \(\mu(t)\), and uncertainties are passed to an IRF-convolved relaxation fit or to the two-temperature model.

The synthetic cooling dataset shows why fit convergence alone does not establish accuracy. Before \(t_{0}\), the thermal broadening is below the instrumental resolution, and the uncertainties exceed the fitted temperature by orders of magnitude, which correctly flags the temperature as undetermined in these frames (Sec.~II D). After excitation, the extracted peak temperature and edge shift exceed the injected values by factors of two to three, because the edge model assigns the spectral weight of the dispersing band above \(E_{F}\) to thermal broadening. Quantitative thermometry therefore requires an integration window free of dispersing bands or a model that accounts for them. Two-temperature fitting to the extracted \(T_{e}(t)\) returns an effective cooling parameter together with the corresponding \(\lambda\langle\Omega^{2}\rangle\) and demonstrates this step of the workflow; quantitative validation requires synthetic data with a specified coupling parameter.

Figure~3 applies the same estimator to series~A. The Fermi-edge fit at a single delay {[}panel~(a){]} and the per-frame temperature {[}panel~(b){]} show an apparent \(T_{e}\) that reaches approximately 2700~K and relaxes toward approximately 600~K over the four-picosecond scan, with the largest uncertainties for the broadest edges. Occupied bands just below \(E_{F}\) contribute to the fitted broadening assigned to temperature, reinforcing the need to check window dependence before interpreting these values as temperature. Series~B (not shown) demonstrates joint tracking of temperature and edge position and returns an apparent edge shift exceeding 100~meV. A shift of this size can include contributions from space charge and surface photovoltage \cite{Hellmann2009,Oloff2016}; fluence-dependent measurements distinguish this from an intrinsic shift. This shows why consistent energy referencing is required before symmetrization. Temperature and edge-position relaxation times agree within two standard deviations, indicating compatible relaxation within the measurement precision. Both quantities, temperature and edge position, are reported as a correlated pair with their uncertainties, ready for subsequent energy-transfer and gap analyses.

\subsection{Per-Frame Peak Tracking and the Band-Edge Gap}\label{per-frame-peak-tracking-and-the-band-edge-gap}

An ROI intensity trace combines changes in occupation, band position, and linewidth. This subsection demonstrates the separation of these contributions by tracking individual spectral features at each time delay, and compares peak-based and edge-based band separation.

In the peak-tracking module, the EDC of a selected angular window is fitted at every delay with a sum of resolution-convolved peak profiles on a slowly varying background. The fitted peak centers and widths are stored as time series, with resampling-based uncertainties that account for correlations between overlapping components. The band-edge module locates the facing edges of two features within user-defined energy windows, using a half-maximum crossing, steepest-slope position, or single-peak center. Their separation is referenced relative to its pre-pump mean.

Figure~4 shows the three-component decomposition for series~A. All three components shift and broaden near \(t_{0}\) {[}panels~(c)--(f){]}, while the widths of p1 and p2 remain broader than their pre-pump values at later delays. Tracking positions and widths separately distinguishes common energy shifts from lineshape changes, and helps interpret the integrated intensity traces in Fig.~2. Common shifts can also be compared with the independently fitted \(E_{F}(t)\) (Sec.~III B). Figure~5 applies the band-edge estimator to the same series. The estimator works directly on the measured EDCs, which makes it applicable to gaps away from \(E_{F}\), where symmetrization is unsuitable. The edge separation decreases by roughly \(25\%\) after excitation and then recovers. A common rigid energy shift cancels in this difference, while linewidth changes move the half-maximum crossings relative to the peak centers, so the result is the separation of the facing edges, which combines band position and linewidth.

Figure~6 illustrates the two estimators within one ROI of series~B, in which two neighboring bands (UB and LB) are tracked through the pump. The facing-edge (UB) separation {[}panel~(d){]} falls sharply relative to its pre-pump value, whereas the separation of the peak maxima {[}panel~(e){]} remains nearly constant while both peaks shift, and the upper-band width {[}panel~(f){]} approximately doubles. Within this analysis, transient broadening accounts for the reduced edge gap, while the band splitting stays constant. Reporting edge separations alongside peak positions and widths therefore helps identify the origin of an apparent gap change.

\subsection{Lifetime Density of Transient Population}\label{lifetime-density-of-transient-population}

A parametric kinetic fit requires the number of exponential components to be chosen in advance. Lifetime-density analysis provides a complementary approach by identifying possible time scales of the same transient without constraining the model order. Here it guides model selection and cross-checks the parametric fit of Sec.~III A.

The trace is represented by exponentials on a fixed logarithmic lifetime grid. The amplitudes \(a(\tau)\) are obtained using regularized least squares \cite{LawsonHanson1974,Hansen1992}. Positive and negative amplitudes allow both decay and rise behavior. The regularization strength is selected at the L-curve corner, balancing agreement with the data against the size of the fitted coefficients.

Figure~7 shows the result for the ROI1 gain of series~A. The reconstruction {[}panel~(a){]} reproduces the rise, the maximum, and the subsequent decay of the trace, with an rms residual of about \(8\%\) of the trace maximum. The recovered density {[}panel~(b){]} is negative at the shortest lifetimes, representing the rise, and alternates in sign at longer lifetimes. These signed coefficients describe the trace within the chosen basis and are not necessarily separate physical processes. Because the inverse problem is ill-conditioned, a candidate time scale is accepted when it is stable against changes of the grid and the regularization strength, and the stable features mark the time scales passed on to the parametric fit. In the workflow this output guides the choice of parametric model order; the rise and decay constants quoted in Sec.~III A are those of the parametric fit.

\subsection{Model-Free Decomposition}\label{model-free-decomposition}

Before a kinetic or oscillatory model is chosen, it is useful to know how many independent spectral patterns a delay series contains and where in energy and momentum they are located. The SVD module provides this overview from the data alone, and its output is used to denoise the data and to select regions and candidate processes for the model-based fits.

The module subtracts the mean pre-pump image, arranges the difference data as a pixel-by-delay matrix, and factorizes it into spectral maps \(u_{i}(E,k)\) and temporal amplitudes \(v_{i}(t)\). The number of retained components is set by the threshold rule of Sec.~II E, and each component is classified from its momentum-integrated profile as occupation-like, lineshape-like, or mixed.

Figure~8 shows the retained components for series~B. The leading component carries most of the variance. Its spectral map has opposite-sign features along the dispersing band {[}panel~(a){]}, while its temporal amplitude changes abruptly at \(t_{0}\) and then relaxes slowly {[}panel~(d){]}. Two weaker components occur on the same band and have different temporal profiles {[}panels~(b),~(c),~(e), and~(f){]}. The variance fraction given with each map measures the share of the difference signal captured by that component.

The synthetic cooling benchmark (not shown), which combines hot-electron cooling, phonon-driven band motion, and a small \(E_{F}\) shift, shows how the decomposition separates overlapping processes. The leading mode shows intensity loss below \(E_{F}\) and gain above it, with a temporal amplitude that follows the population transient in Sec.~III A. The second mode has opposite-sign features across the band branches and oscillates at the input phonon frequency. Its integrated profile is tagged as occupation-like, although its derivative-shaped spectral map indicates band motion. Labels must therefore be interpreted together with the spectral maps and temporal amplitudes. The small injected \(E_{F}\) shift has no separate component of its own, showing that SVD components can combine physical processes. Subsequent model-based fits are needed to distinguish their contributions.

\subsection{Coherent Modes}\label{coherent-modes}

In trARPES, coherent phonons and collective modes appear as small periodic modulations in band position or intensity superimposed on a much larger incoherent transient. This subsection evaluates their detection, statistical support, and amplitude--phase mapping across the band structure. Frequency identifies the mode, while phase and its momentum dependence can indicate the excitation mechanism and the bands to which the mode couples.

The procedure starts from an ROI trace or a tracked peak position. The non-oscillatory background or incoherent response is removed by subtracting an IRF-convolved kinetic fit, and the Fourier spectrum of the residual provides candidate frequencies. Each candidate is compared with a permutation null and checked for consistency between disjoint delay windows before the time-domain model of Eq.~(3) is fitted. Matrix-pencil and Lomb--Scargle estimates provide cross-checks for short or unevenly sampled records, a short-time Fourier spectrogram with ridge extraction follows frequencies that drift with delay, and pixel-by-pixel demodulation at a validated frequency yields amplitude and phase maps.

Three synthetic benchmarks test this workflow. In the two-mode benchmark, MDC peak tracking followed by time-domain fitting recovers both input frequencies within 0.008~THz and returns phases consistent with the displacive and impulsive responses imposed in the generator. Additional peaks in the Fourier spectrum of the same trace fail the test, and only the two injected modes pass the permutation test. In the cooling benchmark, demodulation at the input phonon frequency recovers the antiphase pattern across the band, as expected for a band-position modulation, whereas the maximum of the momentum--frequency map lies at a much lower frequency set by the relaxation background. The largest Fourier amplitude here originates from the incoherent transient, which is why detrending and null testing precede any assignment. In the CDW benchmark, the spectrogram ridge captures the increasing amplitude-mode frequency during gap recovery.

Figure~9 applies the analysis to three ROI traces of series~A. After background subtraction, all three spectra peak at similar frequencies near \(0.8\)~THz. Their differences fall within the frequency resolution of about \(0.25\)~THz set by the four-picosecond record, consistent with a single shared response. In the permutation test, the leading peak exceeds the estimated \(99\%\) threshold in each ROI, while the weaker features at higher frequency stay below it. The spectrogram ridges {[}panels~(e)--(g){]} settle near \(1\)~THz after the initial rise; the early excursions to higher frequency follow the detrended onset and are attributed to it. The 33 unevenly spaced delay points set the precision of the frequency and the damping, and a longer, more finely sampled record is the route to a time-domain fit and a phase-resolved analysis of this response. The figure demonstrates the extraction workflow on measured data, from detrending to the spectrogram ridge.

The demodulation module converts a delay series into amplitude and phase maps at one frequency. Each pixel trace is detrended with a cubic polynomial, multiplied by a Hann window, and projected onto \(e^{- 2\pi if_{0}t}\) over \(t \geq 0\), with the phase referenced to \(t = 0\)~~\cite{Gerber2017,DeGiovannini2020}. Pixels whose amplitude falls below a relative threshold are masked, so that the phase is displayed where it is well constrained; the threshold is a display setting, and statistical support comes from the permutation test. Figure~10 shows the output for series~B at a selected frequency \(f_{0}\). The amplitude follows the dispersing band, and the phase map contains adjacent regions of opposite phase, the pattern expected for a band-position modulation. The dominant bin of the pixel-averaged spectrum varies with the analyzed delay window, which reflects the influence of the relaxation background and of detrending on a short record. The map therefore demonstrates amplitude--phase extraction from measured data at a specified frequency, and the validation chain described above is the step that assigns such a pattern to a coherent mode.

\subsection{Transient Gaps}\label{transient-gaps}

The magnitude of a superconducting or CDW gap, and the rate at which it is suppressed and recovers after excitation, are central observables for photoinduced phase transitions. This subsection tests the extraction of gap dynamics \(\Delta(t)\) and recovery times, and uses the known generator inputs to separate the statistical precision of that pipeline from its accuracy.

At each delay, the EDC at the Fermi momentum is extracted within the selected window, referenced to the corrected Fermi level, symmetrized about it, and fitted with the lineshape defined by Eq.~(4). The fit returns the gap and the broadening parameters with their uncertainties. The resulting \(\Delta(t)\) is then fitted with an IRF-convolved recovery model, and the interval on the recovery time is evaluated with the profile-likelihood and Markov-chain Monte Carlo tools of Sec.~II H.

Figure~11(a)--(d) demonstrates these steps for the superconducting benchmark. The single-frame fits recover the pre-pump gap within \(2\%\) of the input value and follow its suppression and recovery {[}panel~(c){]}, while the single-particle broadening \(\Gamma_{1}\) changes only slightly {[}panel~(d){]}. Within the adopted lineshape, the fits therefore identify the transient as gap suppression with a minor contribution from filling, which is the distinction that the joint evolution of the gap and broadening parameters is designed to provide. However, the single-exponential recovery time exceeds the input value by about \(25\%\). Profile-likelihood and Monte Carlo intervals agree with each other and are much narrower than this offset, showing that precise estimates can still be inaccurate. The corrected Akaike information criterion favors a two-exponential description, which points to the source of the offset: when suppression and recovery overlap, sequential spectral and kinetic fitting spreads the generator's single time constant over two components.

For the CDW benchmark {[}panel~(e){]}, the same fit converges on every frame. It recovers the pre-pump gap to within a few percent and the recovery time to within approximately \(10\%\), and the fitted minimum gap is about \(25\%\) below the input value. This offset quantifies the accuracy of Eq.~(4) applied phenomenologically to a CDW spectrum near maximal melting. Panel~(f) combines two modules: the amplitude-mode frequency from the spectrogram ridge (Sec.~III F) is compared with the square root of the fitted gap. Because the square-root relation was specified in the generator, the high correlation confirms that two independent extraction procedures applied to the same data return mutually consistent results. The same cross-module regression can be applied to measured data to test such a relation in a material.

\subsection{Transient Self-Energy}\label{transient-self-energy}

Dispersion kinks and self-energies provide measures of electron--boson coupling and its response to excitation. Because extraction depends on the assumed bare band, this subsection tests numerical accuracy of the MDC-based extraction and sensitivity to the reference choice.

At each delay, Lorentzian fits to MDCs at a series of energies \(\omega\) give the peak position \(k_{m}(\omega)\) and the width \(\Delta k(\omega)\). Equation~(5) converts these into \(Re\,\Sigma\) and \(Im\,\Sigma\) relative to a reference band that is calibrated before \(t_{0}\) and held fixed at all delays. The coupling parameter \(\lambda\) follows from the low-energy slope of \(Re\,\Sigma\) {[}Eq.~(6){]}, and the series \(\lambda(t)\) is fitted with an IRF-convolved recovery model. A Kramers--Kronig comparison of \(Re\,\Sigma\) and \(Im\,\Sigma\) and a two-velocity kink fit that requires no bare-band input serve as cross-checks.

Figure~12 shows the kink benchmark, in which the injected linear band is used as the reference, which isolates the numerical accuracy of the extraction. For experimental data, the reference is estimated from MDC peaks away from the kink, introducing additional uncertainty. The extracted \(Re\,\Sigma\) peaks at the injected mode energy {[}panel~(c){]}. The Kramers--Kronig comparison agrees best inside the occupied energy window and deviates toward its boundaries, providing a reference-band consistency check. The analysis reproduces the imposed suppression and recovery of \(\lambda\) {[}panels~(d) and~(e){]}, with the fitted recovery time consistent with the input \(800\)~fs within its statistical interval. That interval is the statistical uncertainty for the chosen reference dispersion and slope window; the dependence on these two choices is obtained by repeating the extraction with varied settings.

The two-velocity estimator {[}panel~(f){]} works directly from the measured dispersion. It locates the kink within \(10\%\) of the input but overestimates the coupling by more than a factor of two, because the high-energy slope window still lies within the renormalized dispersion (Sec.~II G). This offset is present at equilibrium, and refitting both slopes at every delay changes the effective reference as the dispersion evolves, so the offset varies through the transient. The comparison therefore quantifies how \(\lambda\) depends on the estimator and on the reference: the fixed-reference analysis is the quantitative route, and the two-velocity fit provides a rapid kink-energy estimate.

The accurate recovery in panel~(e) establishes the numerical performance of Eq.~(5) for the injected spectral model. In an experiment, occupation changes and spectral-weight redistribution also contribute to an MDC-derived \(\lambda(t)\)~~\cite{Sentef2013,Kemper2014}. The linewidth, electronic-temperature, and coherent-mode outputs obtained from the same dataset with the same preprocessing, provide the complementary information needed to distinguish these contributions from a change in the coupling itself.

\section{SUMMARY AND OUTLOOK:}\label{summary-and-outlook}

We have presented DT-ARPES, an analysis platform that takes a trARPES delay series \(I(E,k,t)\) from detector images to fitted dynamical parameters within a common data structure. Its numerical core, accessible through both a graphical interface and scripted recipes, implements the processing chain examined in Sec.~III, which covers ROI kinetics with IRF-convolved fitting, global analysis with decay-associated spectra, and lifetime-density maps; Fermi-edge thermometry with two-temperature fitting; multi-peak tracking and band-edge gap estimation; SVD; coherent-mode analysis; symmetrized-EDC gap fitting; and MDC-based self-energy extraction. All modules share one statistical layer for model selection, uncertainty estimation, and residual checks. Every registered operation is recorded as a replayable recipes, while scan alignment, binning, cleaning, compression, and denoising support the processing workflow.

Each module was exercised on synthetic datasets that test recovery against known inputs, and two experimental delay series demonstrate practical applications. Accurate recovery is achieved for shared lifetimes, coherent-mode frequencies and phases, and the transient coupling extracted against a known reference band. The benchmarks also quantify the biases that arise when the fitted model differs from the generator: in the electronic temperature when band structure outside the model enters the edge window, in the gap-recovery time obtained by sequential fitting, and in the coupling inferred from the two-velocity estimate. For these reasons, DT-ARPES reports fit quality, statistical precision, and sensitivity to the spectral window, lineshape, and reference band as separate diagnostics. Because the synthetic generators store their injected parameters and the recovery tests are repeated as regression checks, the same suite can serve as a reference against which other extraction methods are compared.

We anticipate multifaceted utilization of this tool-set. During real-time measurement, the reductions and fits can be applied to delay series as they are acquired, so that ROI traces, difference maps, and edge fits inform the choice of delay range, sampling, and counting time while the experiment is running. This workflow has optimized the tr-ARPES measurements at CINT, LANL. After acquisition, replayable recipes preserve the steps from raw spectra to reported parameters and allow the workflow to be transferred across datasets, users, and instruments. Synthetic datasets also provide a controlled setting for developing and testing new methods.

The benchmark suite will be extended to nonthermal distributions~~\cite{Rethfeld2002,Fann1992}, a lattice temperature \cite{Waldecker2016}, and matrix-element structure \cite{Chinook2019}, each of which affects the estimators tested here. The data model will be extended from single cuts to the \(I\left( E,k_{x},k_{y},t \right)\) volumes produced by momentum microscopes~~\cite{Maklar2020,Madeo2020}, requiring more efficient binning and compression. Linking the recipes and the NeXus export to FAIR data infrastructure~~\cite{FAIRmat,Wilkinson2016} will support archiving and reuse of data together with their analyses. Finally, consistently processed experimental series and synthetic datasets with known inputs will also provide training and validation resources for future machine-learning methods for denoising and parameter extraction.

\section*{DATA AND CODE AVAILABILITY:}\label{data-and-code-availability}
\addcontentsline{toc}{section}{DATA AND CODE AVAILABILITY:}

The synthetic data sets, the generator scripts that store their injected parameters as metadata, the scripts that regenerate the figures, and the DT-ARPES source will be released at \textbf{{[}link to be added later{]}}. The data sets are distributed as HDF5 with NeXus NXmpes export~~\cite{FAIRmat}.

\section*{ACKNOWLEDGMENTS:}\label{acknowledgments}
\addcontentsline{toc}{section}{ACKNOWLEDGMENTS:}

This work was performed, in part, at the Center for Integrated Nanotechnologies, an Office of Science User Facility operated for the U.S. Department of Energy (DOE) Office of Science. Los Alamos National Laboratory, an affirmative action equal opportunity employer, is managed by Triad National Security, LLC for the U.S. Department of Energy's NNSA, under contract 89233218CNA000001.

\clearpage
\begin{figure}[p]
\centering
\includegraphics[width=\linewidth,height=0.8\textheight,keepaspectratio]{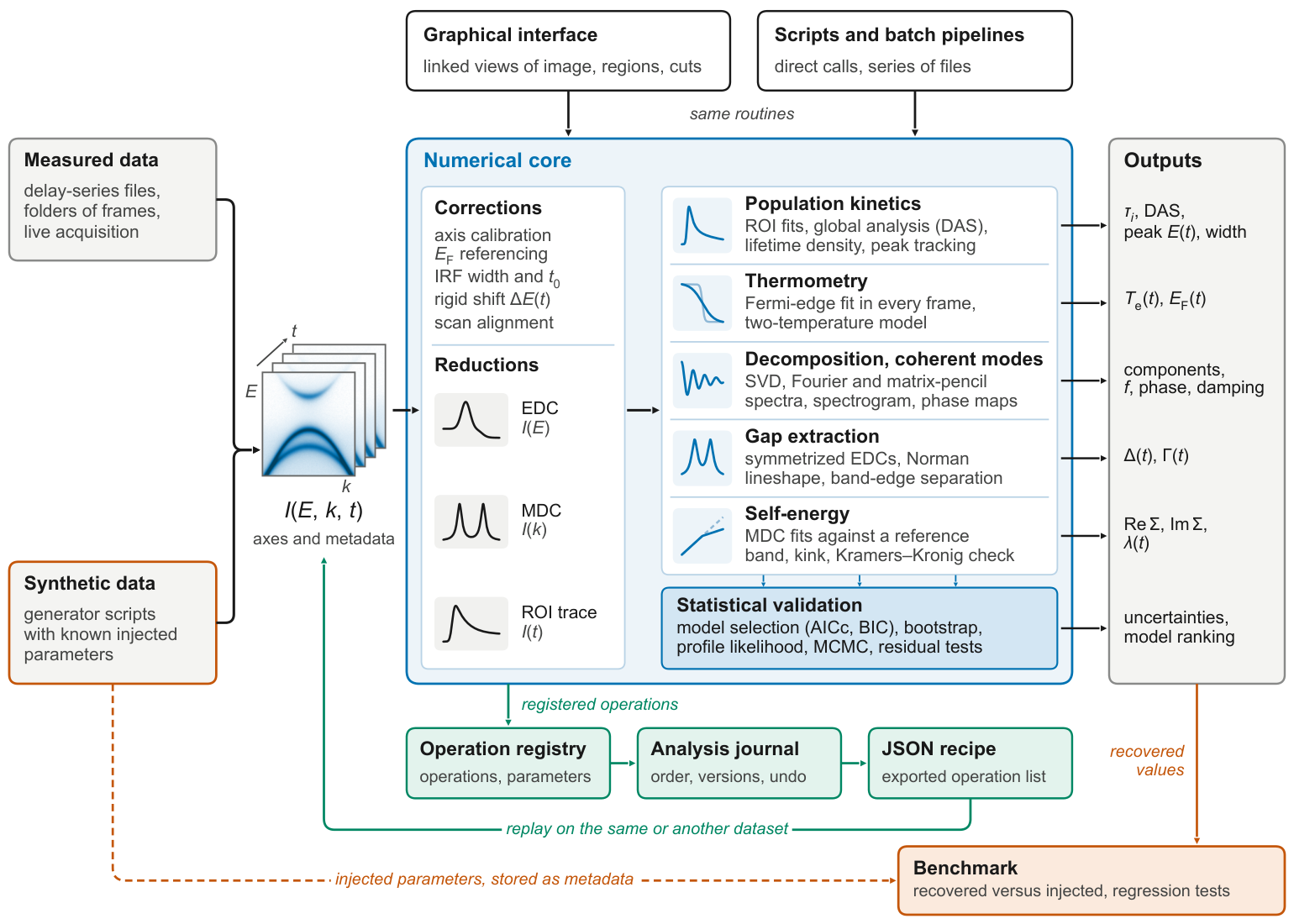}
\caption{Structure of DT-ARPES and the workflow examined in this work. Measured delay series and synthetic datasets (left) are loaded into the data object \(I(E,k,t)\), which carries calibrated axes and metadata. The numerical core (blue) applies the corrections, forms the three reductions {[}energy distribution curve (EDC), momentum distribution curve (MDC), and region-of-interest (ROI) trace{]}, and passes them to five analysis modules; the quantities returned by each module are listed at the right. All modules share one statistical layer for model selection, uncertainty estimation, and residual diagnostics. The graphical interface and scripts (top) call the same routines. Registered operations are recorded in the analysis journal and exported as a JSON recipe that can be replayed on the same or another dataset (green). For synthetic data, the injected parameters are stored as metadata and compared with the recovered values in the benchmark and in regression tests (orange, dashed). The intensity maps and the small curves inside the boxes are illustrative. IRF, instrument response function; \(t_{0}\), time zero; \(\Delta E(t)\), rigid energy shift; DAS, decay-associated spectra; SVD, singular value decomposition; AICc and BIC, corrected Akaike and Bayesian information criteria; MCMC, Markov chain Monte Carlo; \(\tau_{i}\), relaxation times; \(T_{e}\), electronic temperature; \(E_{F}\), Fermi-edge position; \(f\), mode frequency; \(\Delta\) and \(\Gamma\), gap and broadening; \(\Sigma\), self-energy; \(\lambda\), electron--boson coupling.}
\label{fig:1}
\end{figure}

\begin{figure}[p]
\centering
\includegraphics[width=\linewidth,height=0.8\textheight,keepaspectratio]{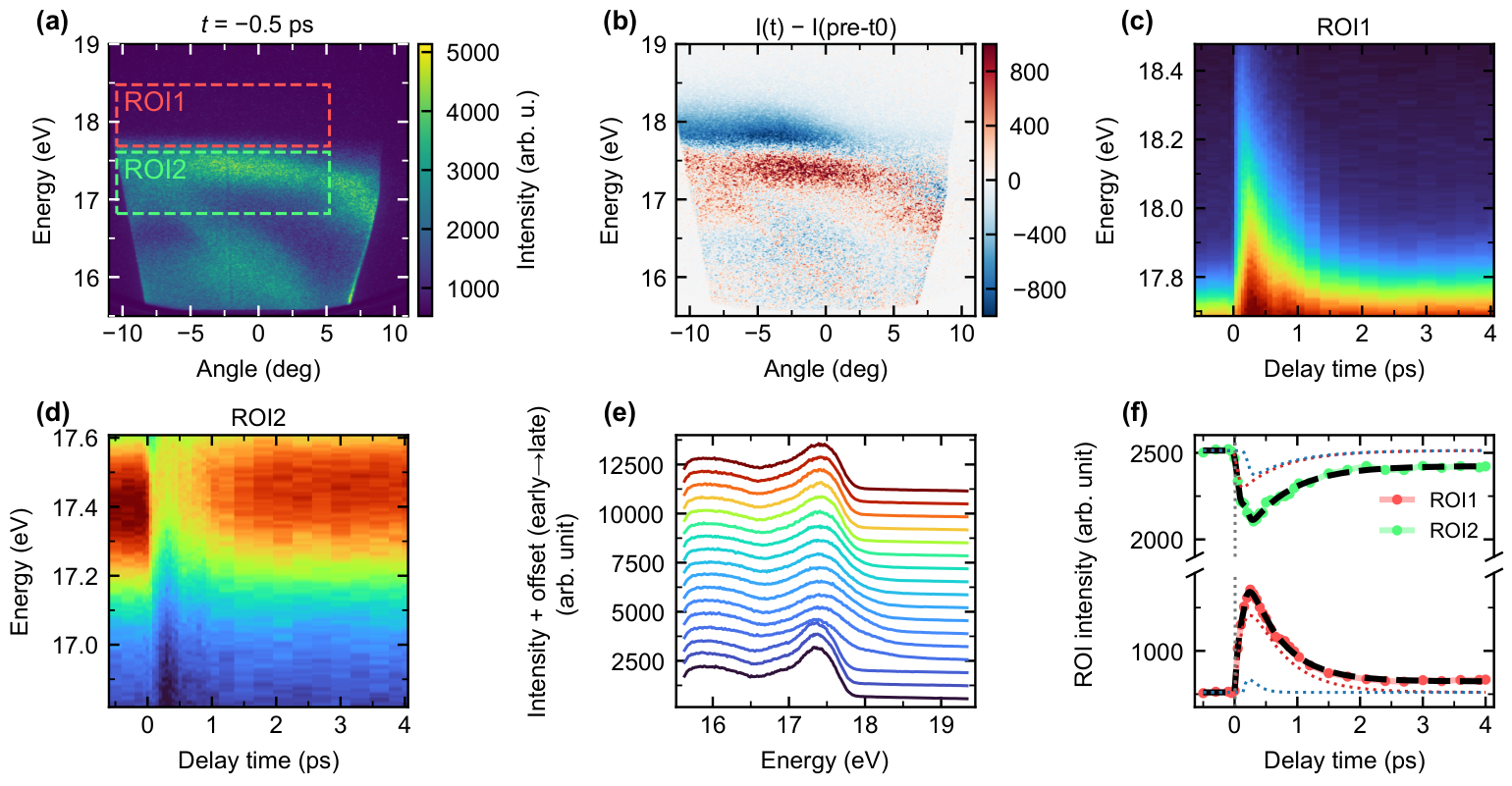}
\caption{Population dynamics on series~A. (a)~Equilibrium frame \(I(E,\theta)\) at \(t = - 0.5\)~ps with ROI1 (red, \(E \approx 17.6\)--\(18.5\)~eV, above \(E_{F}\)) and ROI2 (green, \(E \approx 16.9\)--\(17.6\)~eV, the occupied band). (b)~Difference map after excitation (at \(\Delta t = + 0.4\)~ps): gain (blue) above \(E_{F}\), loss (red) in the band. (c),(d)~ROI1 and ROI2 energy--delay maps; delay cells are drawn at their true, uneven widths. (e)~Momentum-integrated EDCs from the earliest (bottom) to the latest (top) frame. (f)~ROI traces (symbols) with two-component IRF-convolved rise-and-decay fits (dashed) and their components (dotted).}
\label{fig:2}
\end{figure}

\begin{figure}[p]
\centering
\includegraphics[width=\linewidth,height=0.8\textheight,keepaspectratio]{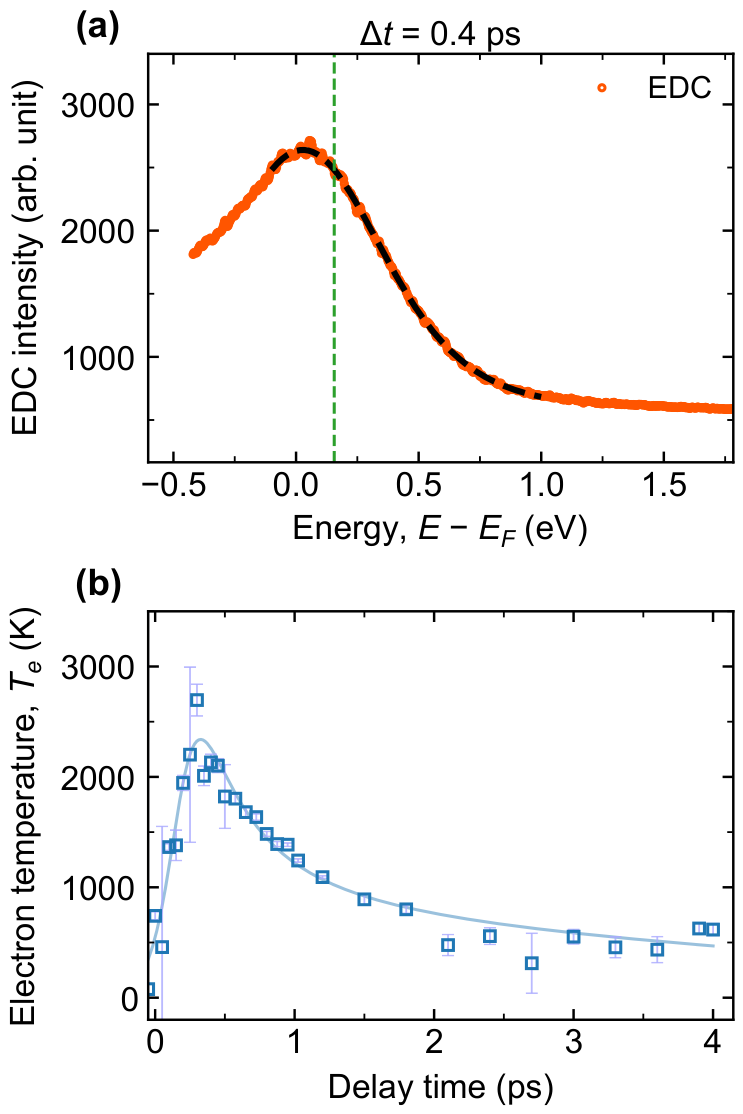}
\caption{Fermi-edge thermometry on series~A. (a)~Momentum-integrated EDC at \(+ 0.4\)~ps (circles) with the resolution-convolved Fermi-Dirac fit (dashed); the vertical line marks the fitted \(E_{F}\). (b)~Electronic temperature per frame with \(1\sigma\) error bars and an IRF-convolved rise-and-relaxation fit (line).}
\label{fig:3}
\end{figure}

\begin{figure}[p]
\centering
\includegraphics[width=\linewidth,height=0.8\textheight,keepaspectratio]{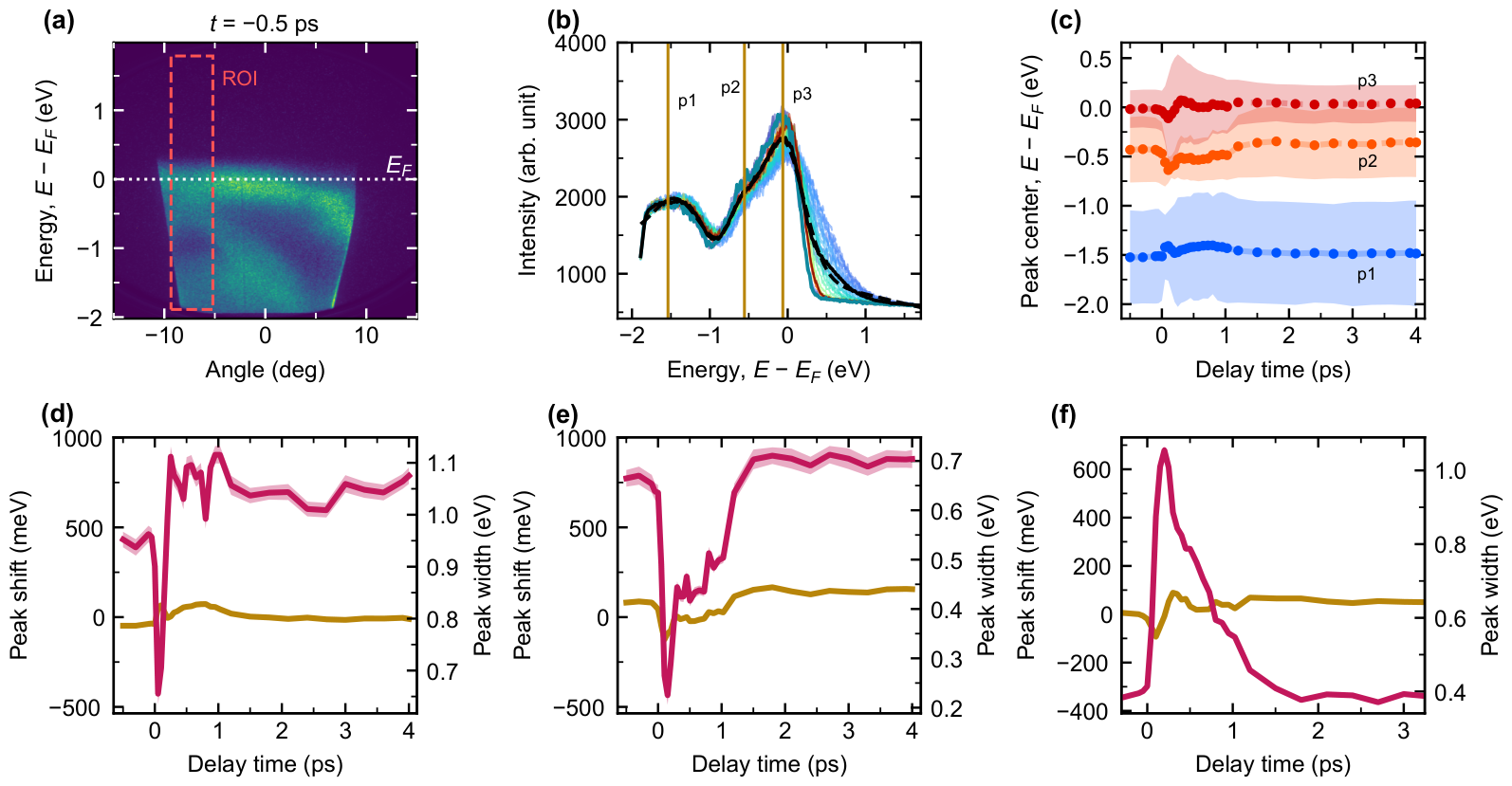}
\caption{Per-frame multi-peak tracking of EDCs on series~A. (a)~Pre-pump frame (\(t = - 0.5\)~ps) with the EDC region (dashed, \(\theta \approx - 10^{\circ}\) to \(- 2^{\circ}\)). (b)~ROI EDCs at every delay (colour, early to late) with the three-peak fit of one frame (black dashed) and the fitted centres of p1, p2, and p3. (c)~Fitted centres against delay with resampled uncertainty bands. (d)--(f)~Shift of the centre (left axis) and width (right axis) of p1, p2, and p3 against delay.}
\label{fig:4}
\end{figure}

\begin{figure}[p]
\centering
\includegraphics[width=\linewidth,height=0.8\textheight,keepaspectratio]{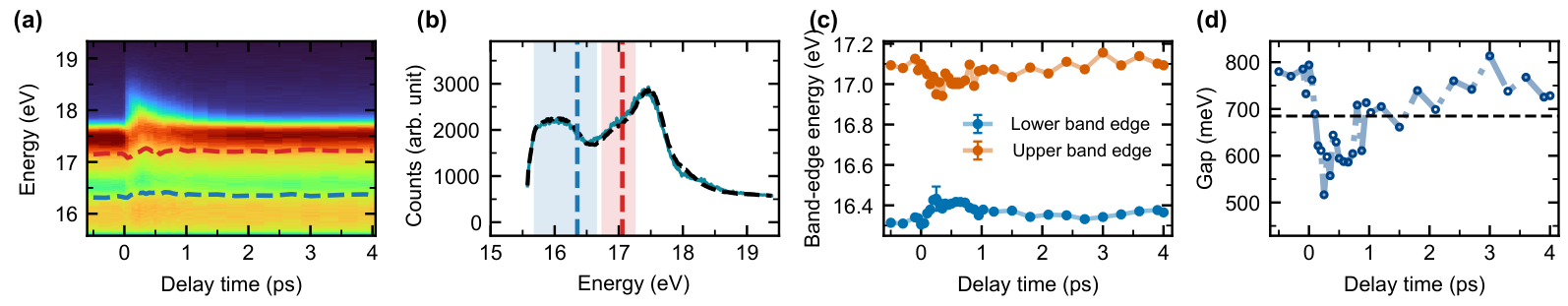}
\caption{Band-edge gap on series~A. (a)~ROI energy--delay map with the tracked lower (blue) and upper (red) band edges. (b)~Pre-pump ROI EDC with the two edge windows (shaded) and the fitted edges (dashed). (c)~Band edges against delay with error bars. (d)~Gap \(E_{high} - E_{low}\) against delay; the dashed line is the pre-pump value.}
\label{fig:5}
\end{figure}

\begin{figure}[p]
\centering
\includegraphics[width=\linewidth,height=0.8\textheight,keepaspectratio]{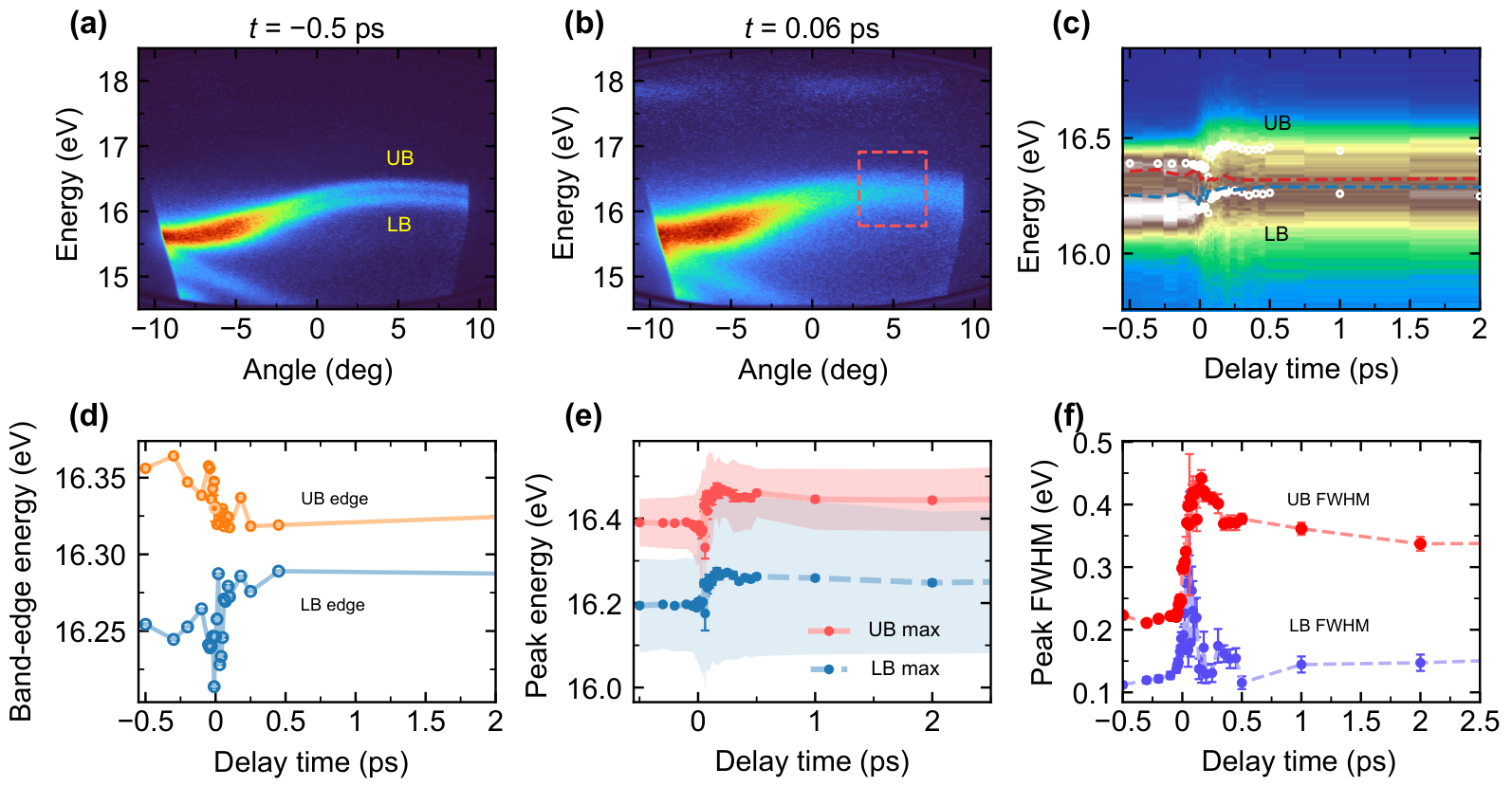}
\caption{Two neighbouring bands tracked through the pump in series~B. (a)~Pre-pump frame (\(t = - 0.5\)~ps) with the upper (UB) and lower (LB) band near \(16.3\)~eV at positive emission angle. (b)~Frame at \(t = + 0.06\)~ps with the ROI (dashed, \(\theta \approx 3^{\circ}\) to \(7^{\circ}\)). (c)~ROI energy--delay map with the tracked UB and LB positions. (d)~Band edges of UB (orange) and LB (blue) against delay. (e)~Peak energies of UB (red) and LB (blue) with resampled uncertainty bands. (f)~Peak widths (FWHM) of UB and LB against delay.}
\label{fig:6}
\end{figure}

\begin{figure}[p]
\centering
\includegraphics[width=\linewidth,height=0.8\textheight,keepaspectratio]{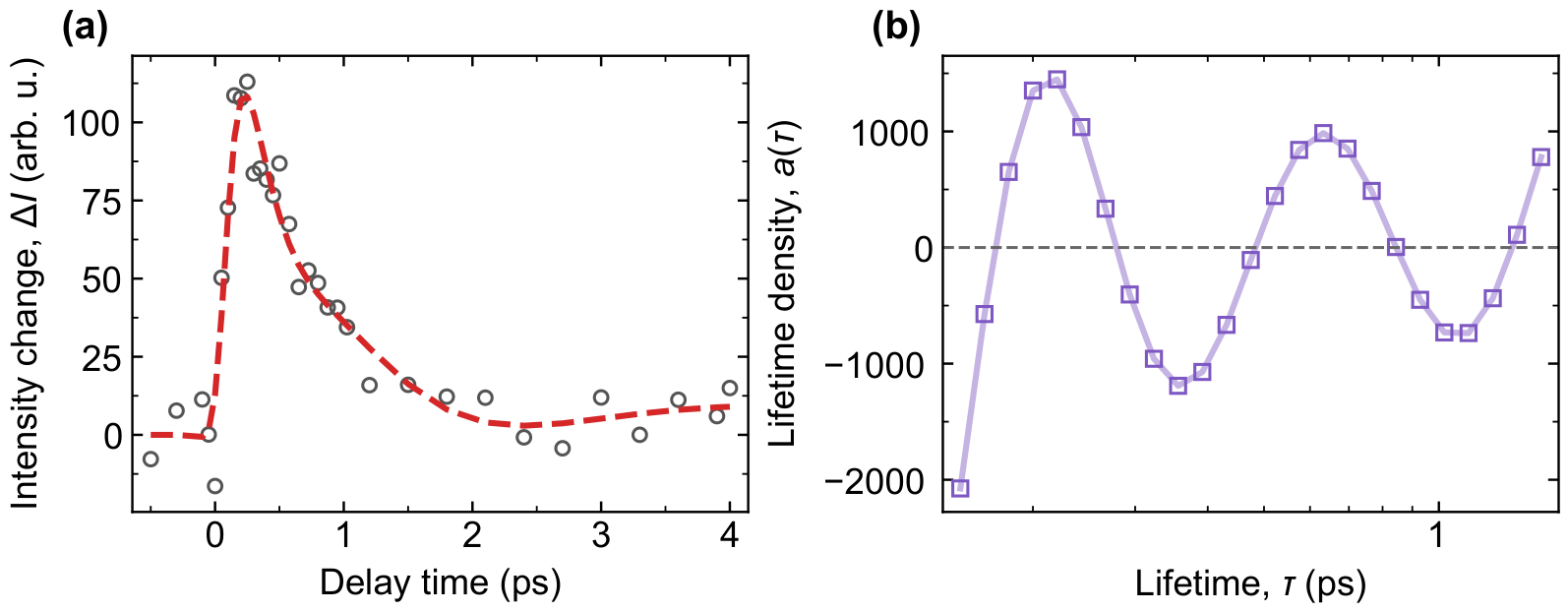}
\caption{Lifetime-density analysis of the ROI1 transient of Fig.~2(f). (a)~Baseline-subtracted trace (circles) with the lifetime-density reconstruction (dashed). (b)~Regularized lifetime density \(a(\tau)\) on a logarithmic \(\tau\) axis. A rise appears as a negative amplitude at short lifetime and a decay as a positive amplitude at longer lifetime.}
\label{fig:7}
\end{figure}

\begin{figure}[p]
\centering
\includegraphics[width=\linewidth,height=0.8\textheight,keepaspectratio]{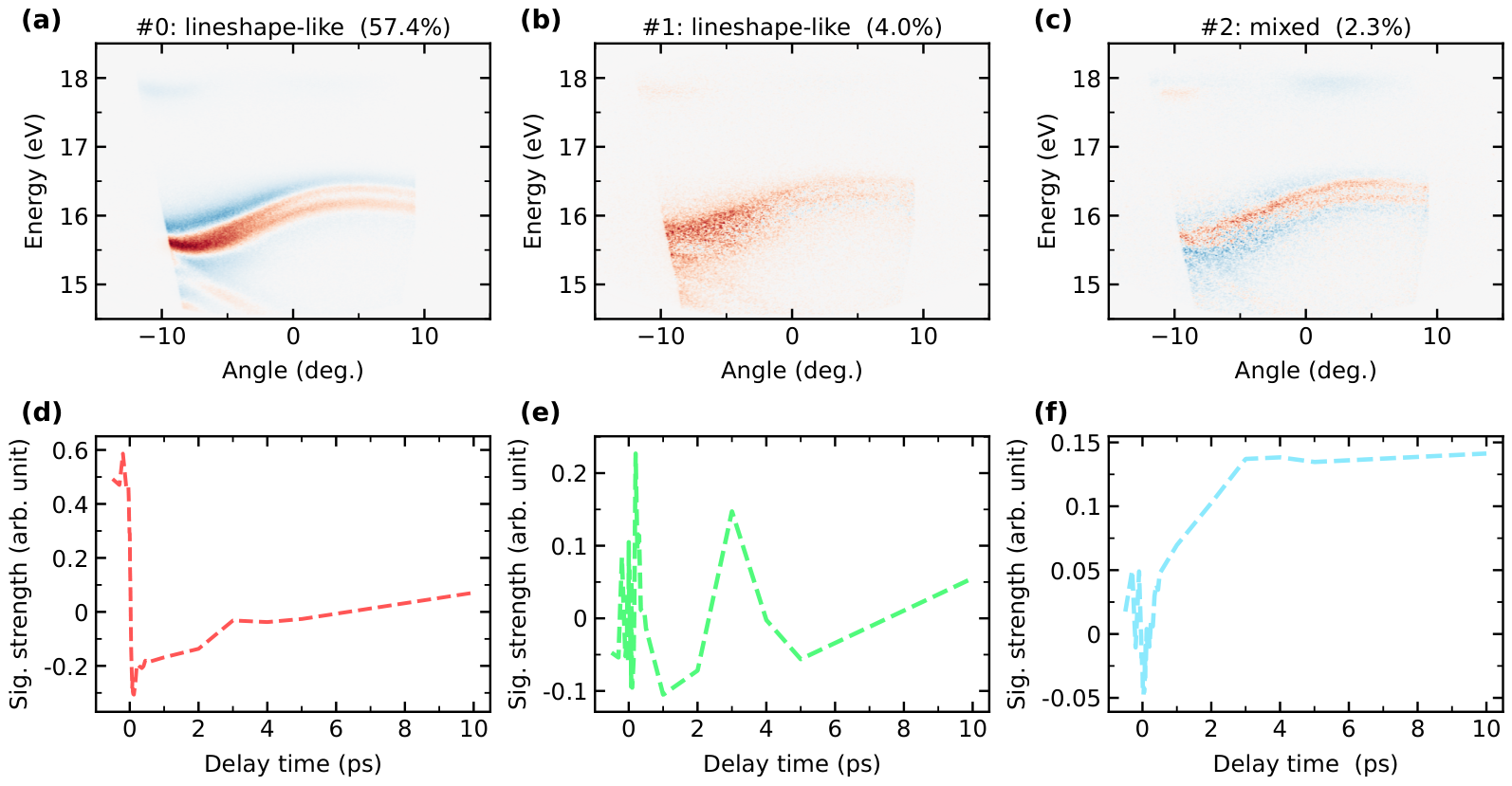}
\caption{Singular-value decomposition of the difference data set of series~B after subtraction of the mean pre-\(t_{0}\) image. (a)--(c)~Retained spectral patterns \(u_{i}\) against energy and emission angle (red positive, blue negative); each panel title gives the classification tag based on the momentum-integrated profile and the variance fraction. (d)--(f)~Temporal amplitudes \(v_{i}(t)\) of the spectral patterns in panels~(a)--(c).}
\label{fig:8}
\end{figure}

\begin{figure}[p]
\centering
\includegraphics[width=\linewidth,height=0.8\textheight,keepaspectratio]{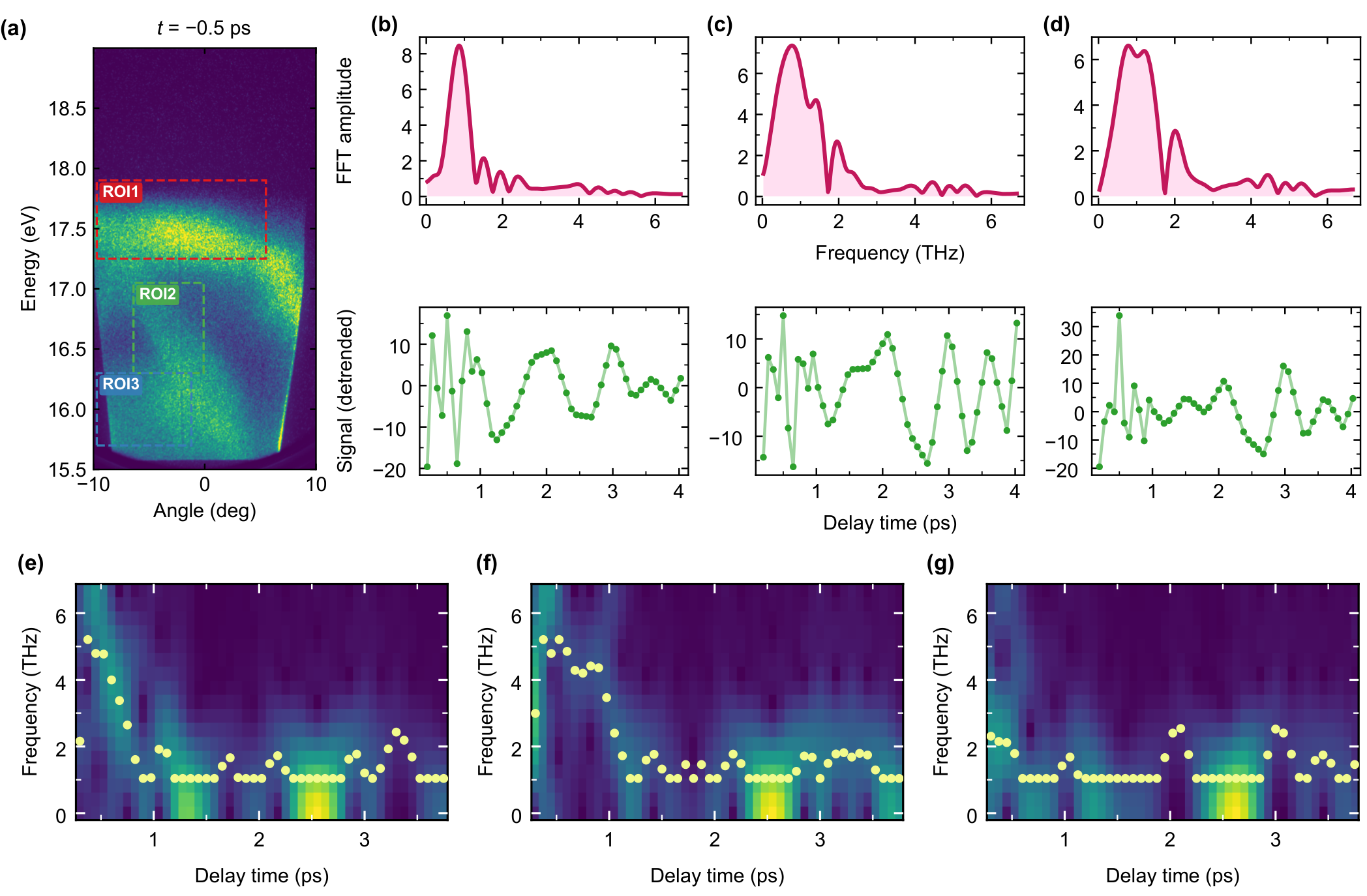}
\caption{Oscillatory component of three ROI traces of series~A. (a)~Pre-pump frame (\(t = - 0.5\)~ps) with ROI\#1\textasciitilde3. (b)--(d)~Top: Fourier amplitude spectra of the detrended ROI1, ROI2, and ROI3 traces. Bottom: the detrended traces (IRF-convolved incoherent response subtracted), \(0.2\) to \(4\)~ps. (e)--(g)~Short-time Fourier spectrograms of the same three traces, 0--7~THz against delay, with the extracted ridge \(f_{pk}(t)\) (dots).}
\label{fig:9}
\end{figure}

\begin{figure}[p]
\centering
\includegraphics[width=\linewidth,height=0.8\textheight,keepaspectratio]{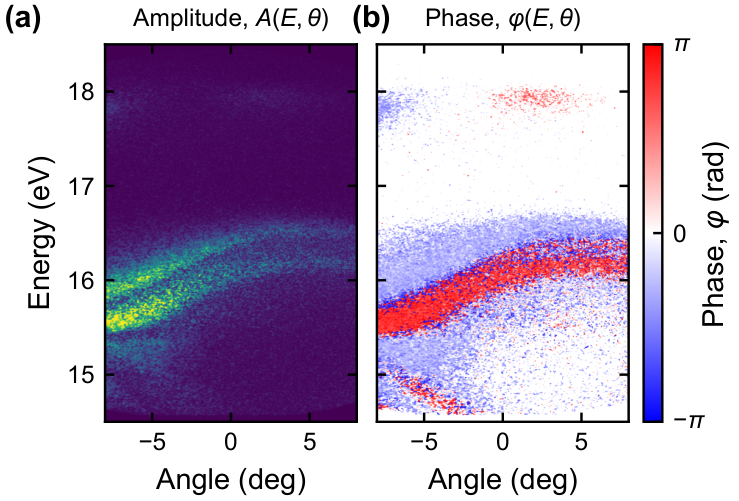}
\caption{Pixel-by-pixel lock-in demodulation of series~B at \(f_{0} = 0.795\)~THz, delays \(t \geq 0\), angle window \(\pm 8^{\circ}\). (a)~Demodulated amplitude \(A(E,\theta)\). (b)~Phase \(\varphi(E,\theta)\) of the same demodulation (red and blue are opposite phase), shown only where \(A\) exceeds \(4\%\) of its maximum. Opposite phases across a band indicate a band-position modulation, and a spatially uniform phase indicates an amplitude or occupation modulation.}
\label{fig:10}
\end{figure}

\begin{figure}[p]
\centering
\includegraphics[width=\linewidth,height=0.8\textheight,keepaspectratio]{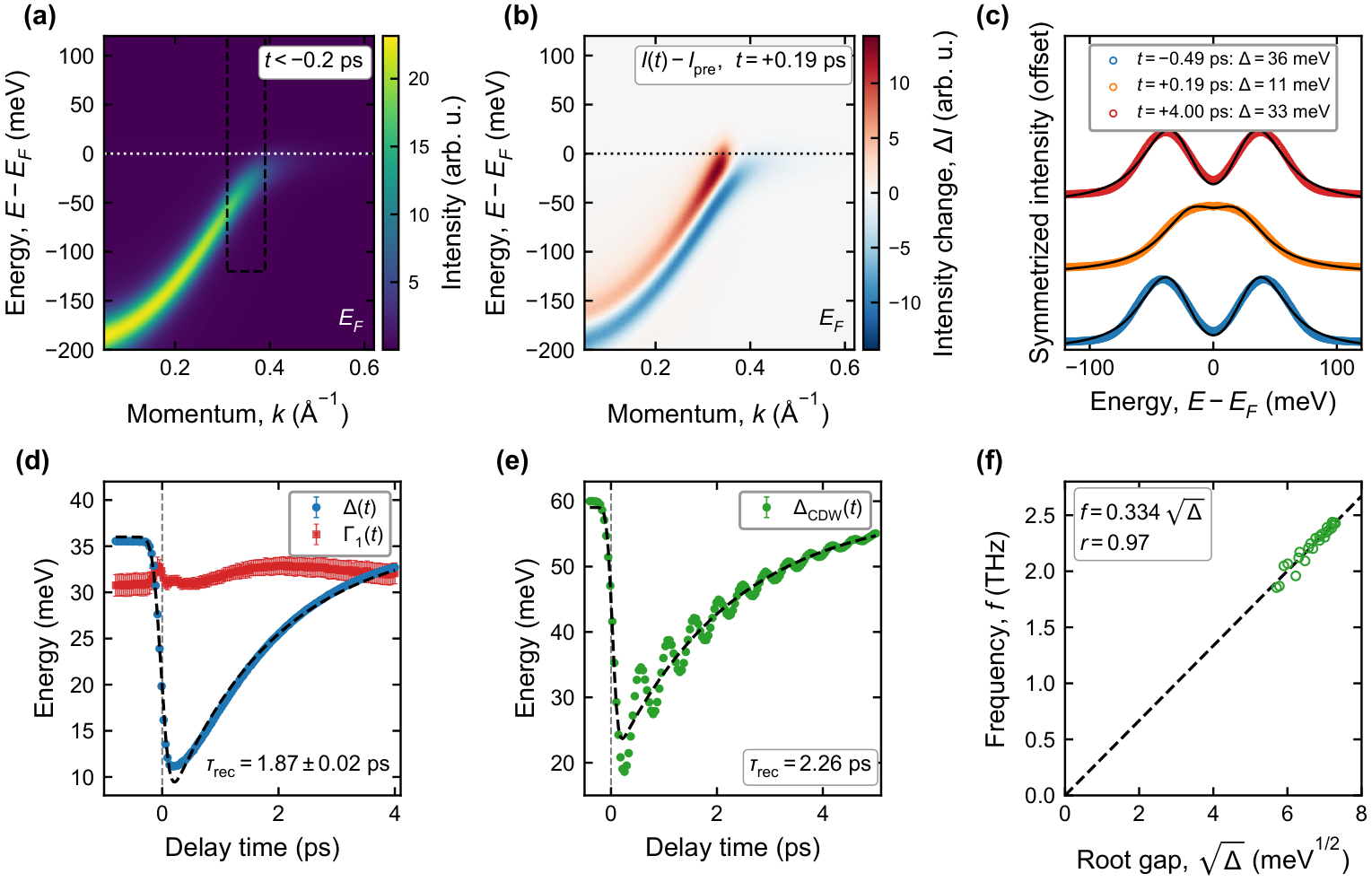}
\caption{Transient gaps on the superconducting and CDW benchmarks. (a)~Pre-pump spectrum of the superconducting data set (\(k_{F} = 0.350\)~Å\(^{- 1}\), \(\sigma_{res} = 12\)~meV); dashed box, EDC window. (b)~Difference map at the melt minimum \(t = + 0.19\)~ps. (c)~Symmetrized \(k_{F}\) EDCs at \(t = - 0.49\), \(+ 0.19\), \(+ 4.00\)~ps with Norman fits {[}Eq.~(4){]}. (d)~\(\Delta(t)\) (blue) and \(\Gamma_{1}(t)\) (red) with an IRF-convolved single-exponential recovery fit (dashed), \(\tau_{rec} = 1.87 \pm 0.02\)~ps against an injected \(1.5\)~ps. (e)~\(\Delta_{CDW}(t)\) for the CDW data set (injected \(60 \rightarrow 25\)~meV, \(\tau = 2.5\)~ps); fit \(\tau_{rec} = 2.26\)~ps. (f)~Amplitude-mode frequency from the spectrogram ridge against \(\sqrt{\Delta}\) from the Norman fit: \(f = 0.334\sqrt{\Delta}\) (THz, meV\(^{1/2}\)), \(r = 0.97\).}
\label{fig:11}
\end{figure}

\begin{figure}[p]
\centering
\includegraphics[width=\linewidth,height=0.8\textheight,keepaspectratio]{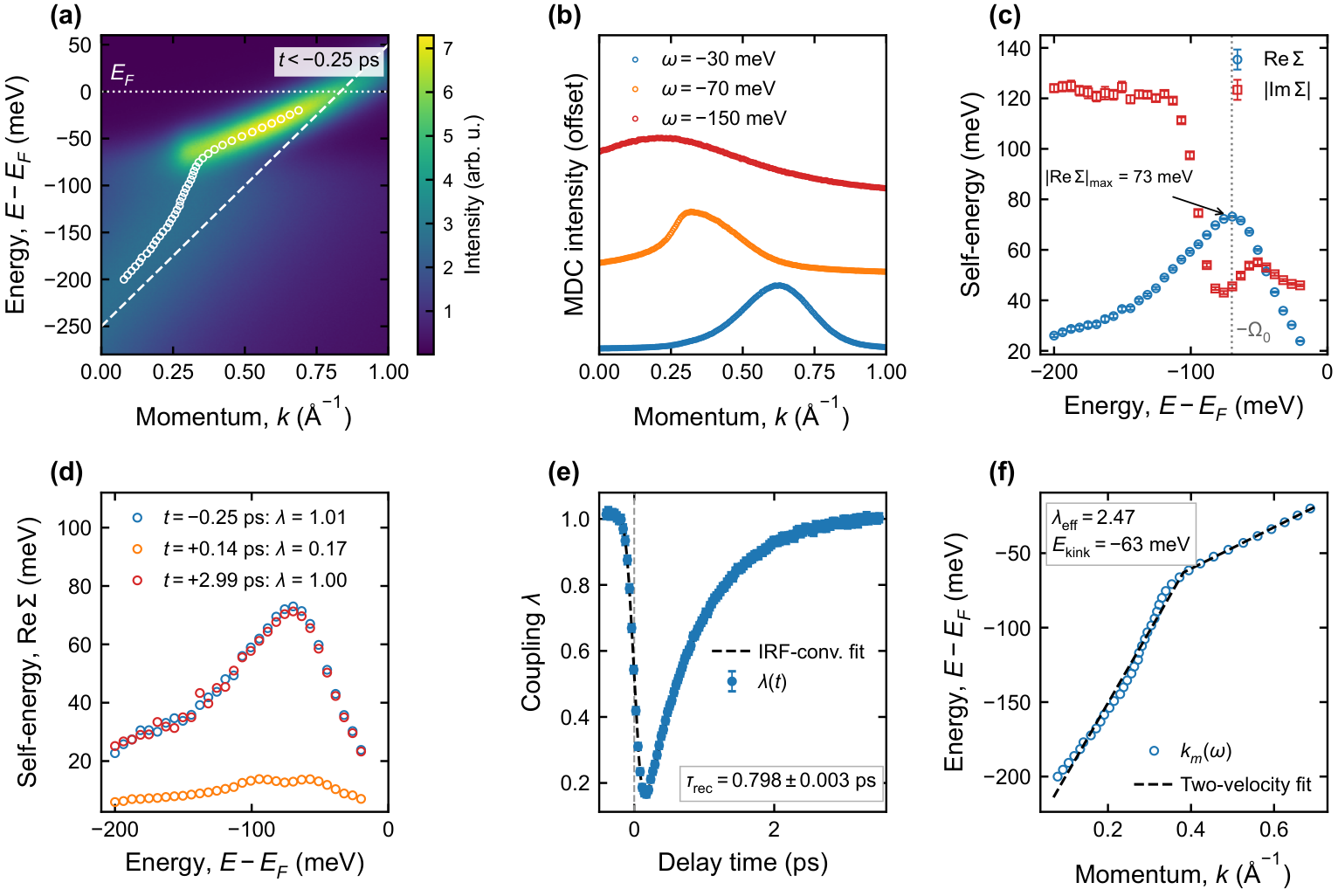}
\caption{Transient self-energy of the kink benchmark (injected \(\Omega_{0} = 70\)~meV, \(\lambda_{0} = 1.0\) quenched to \(\approx 0.2\), recovering with \(\tau = 0.8\)~ps; 15~meV resolution). (a)~Pre-\(t_{0}\) spectrum with the MDC dispersion \(k_{m}(\omega)\) (circles) and the fixed reference band (dashed). (b)~MDC cuts at \(\omega = - 30\), \(- 70\), \(- 150\)~meV. (c)~Equilibrium \(Re\,\Sigma\) (blue) and \(|Im\,\Sigma|\) (red); \(|Re\,\Sigma|\) peaks at \(73\)~meV at \(\omega = - \Omega_{0}\). (d)~\(Re\,\Sigma(\omega)\) at three delays on the same reference band: \(\lambda = 1.01\) (\(- 0.25\)~ps), \(0.17\) (\(+ 0.14\)~ps), \(1.00\) (\(+ 2.99\)~ps). (e)~\(\lambda(t)\) with an IRF-convolved recovery fit, \(\tau_{rec} = 0.798 \pm 0.003\)~ps. (f)~Same dispersion, bare-band-free two-velocity fit: \(\lambda_{eff} = 2.47\), \(E_{kink} = - 63\)~meV.}
\label{fig:12}
\end{figure}

\end{document}